\let\KernelLabel\label
\documentclass[
aps,
prl,
reprint,
groupedaddress,
letterpaper,
amsmath,
amssymb,
floatfix
]{revtex4-2}
\usepackage[T1]{fontenc}
\usepackage{lmodern,graphicx,bm,xcolor,microtype}
\definecolor{ink}{HTML}{174C60}
\makeatletter
\@ifl@t@r\fmtversion{2023-06-01}{%
  \let\label\KernelLabel
  \let\ltx@label\label
}{}
\patchcmd{\@bibdataout@aps}{author="08"}{author="48"}{}{}
\patchcmd{\@bibdataout@aps}{author="08"}{author="48"}{}{}
\makeatother
\AtBeginEnvironment{thebibliography}{\raggedright}
\usepackage[pdftitle={Gaussian Quantum Texture},colorlinks=true,linkcolor=ink,citecolor=ink,urlcolor=ink]{hyperref}
\makeatletter
\@ifclassloaded{revtex4-2}{%
  \@ifpackageloaded{array}{}{%
    \let\GT@tabclassz\@tabclassz@LaTeX
    \patchcmd{\GT@tabclassz}{\hfil\ignorespaces}{\hfil\hskip1sp\ignorespaces}{%
      \ifx\@tabclassz\GT@tabclassz
        \patchcmd{\@tabclassz@ltx}{\hfil\array@row@rst}{\hfil\hskip1sp\array@row@rst}{%
          \let\@tabclassz@LaTeX\GT@tabclassz
        }{}%
      \fi
    }{}%
    \protected\edef\GT@tabularcr{\unexpanded\expandafter{\@tabularcr@LaTeX}}%
    \ifx\@tabularcr\GT@tabularcr
      \protected\edef\@tabularcr@ltx{\unexpanded\expandafter{\@tabularcr@ltx}}%
      \let\@tabularcr@LaTeX\GT@tabularcr
    \fi
    \def\GT@yargarraycr#1{\cr\noalign{\@vspace@calcify{#1}}}%
    \ifx\@yargarraycr\GT@yargarraycr
      \@ifundefined{@vspace@calcify}{}{%
        \def\@yargarraycr@ltx#1{\cr\noalign{\penalty\@tbpen\@vspace@calcify{#1}}}%
        \let\@yargarraycr@LaTeX\GT@yargarraycr
      }%
    \fi
  }%
}{}%
\makeatother
\begin{document}
\title{Gaussian Quantum Texture}
%%%%%%%%%%%%%%%%%%%%%%%%%%%%%%%%%%%%%%%%%%%%%%%%%%%%%%%%%%%%%%%%
 \author{Siwei Li}
 \affiliation{School of Mathematics and Statistics, Hainan Normal University, Haikou 571158, China}
%%%%%%%%%%%%%%%%%%%%%%%%%%%%%%%%%%%%%%%%%%%%%%%%%%%%%%%%%%%%%%%%
\author{Xiaofen Huang} 
\email{huangxf1206@163.com}
\affiliation{School of Mathematics and Statistics, Hainan Normal University, Haikou 571158, China}
%%%%%%%%%%%%%%%%%%%%%%%%%%%%%%%%%%%%%%%%%%%%%%%%%%%%%%%%%%%%%%%%
\begin{abstract}
We extend the notion of quantum-state texture from finite-dimensional systems to bosonic Gaussian states. By comparing states with the same mean excitation number, we overcome the difficulty arising from the infinite-dimensional Fock space and establish texture measures that preserve the limiting differences of the original texture measure. The resulting Gaussian texture can be evaluated from the first moments and covariance matrix. We show that, for any positive mean excitation number, zero-texture Gaussian states are necessarily pure and, for two or more modes, entangled across every bipartition. Moreover, when displacement is allowed, both displacement and squeezing are necessary to achieve zero texture. We establish the composition law of Gaussian texture and investigate its relation to phase information and Gaussian state reconstruction. Finally, we show how Gaussian texture can be used to detect genuine multipartite entanglement with finite phase resolution.
\end{abstract}
\maketitle
%%%%%%%%%%%%%%%%%%%%%%%%%%%%%%%%%%%%%%%%%%%%%%%%%%%%%%%%%%%%%%%%
\textit{Introduction---}Quantum-state texture depends on the choice of basis~\cite{parisio,wang,advances}.
It characterizes how far a quantum state departs from a uniform
superposition of the basis states. For a $D$-dimensional
quantum system with an orthonormal basis
$\{|j\rangle\}_{j=0}^{D-1}$, the uniform superposition is given by
$|f_D\rangle=D^{-1/2}\sum_{j=0}^{D-1}|j\rangle$.
All elements of the corresponding density matrix are equal.
The original measure of quantum-state texture, called rugosity,
is defined as
\begin{equation}
	\mathfrak R(\rho)=-\ln\langle f_D|\rho|f_D\rangle
	=-\ln\!\left(\frac{1}{D}
	\sum_{j,k=0}^{D-1}\rho_{jk}\right).
\end{equation}
Unlike measures based on the absolute values of density matrix
elements~\cite{xumod}, rugosity is sensitive to the phases of
the off-diagonal elements. Other measures of quantum-state
texture have also been introduced based on R\'enyi
divergences~\cite{chenlei}. Moreover, for a binary measurement
that projects onto $|f_D\rangle$, rugosity can be understood
as the classical relative entropy of the outcome distribution
of the reference state with respect to that of
$\rho$~\cite{celeri}.
The existing theory of quantum-state texture mainly concerns
finite-dimensional systems. Its extension to continuous-variable
systems is not straightforward. In a bosonic system, the Fock
basis contains infinitely many number states, and a uniform
superposition of all these states cannot be normalized.
Furthermore, increasing the mean excitation number allows
a state to achieve a more concentrated phase distribution.
It is therefore natural to compare states with the same mean
excitation number before taking the infinite-dimensional limit.
Gaussian states play an important role in continuous-variable
quantum information and are completely characterized by their
first moments and covariance matrices. This makes it possible
to study various quantum properties directly in terms of these
quantities~\cite{giorda,adesso,xu}.
In this work, we extend the notion of quantum-state texture
to bosonic Gaussian states. We show that, although the original
rugosity diverges in the infinite-dimensional limit, the
difference between the rugosities of two Gaussian states
remains finite whenever their joint canonical phase densities
are positive~\cite{lahti,barnett}. By comparing Gaussian
states with the same mean excitation number, we establish
texture measures for general Gaussian states and Gaussian
states with zero first moments. These measures can be
evaluated directly from the first moments and covariance
matrices of Gaussian states.
%%%%%%%%%%%%%%%%%%%%%%%%%%%%%%%%%%%%%%%%%%%%%%%%%%%%%%%%%%%%%%%%

\textit{From rugosity to Gaussian texture---}Fix the physical modes and the phases of their Fock bases. In a finite set $W$ of number configurations, let $P_W$ project onto their span and $\rho_W=P_W\rho P_W/\operatorname{Tr}(P_W\rho)$ whenever the denominator is positive. At local reference phases $\boldsymbol\theta$, the flat vector has components $e^{i\boldsymbol n\cdot\boldsymbol\theta}/\sqrt{|W|}$. Thus
\begin{equation}
 \mathfrak R_W(\rho)=\ln|W|-\ln\Sigma_{\rho_W}(\boldsymbol\theta),
\end{equation}
where, for any Gaussian state or its finite projection,
\begin{equation}
 \Sigma_\rho(\boldsymbol\theta)=\sum_{\boldsymbol n,\boldsymbol k}\rho_{\boldsymbol n\boldsymbol k}
 e^{-i(\boldsymbol n-\boldsymbol k)\cdot\boldsymbol\theta}.
 \label{readout}
\end{equation}
This is the density with respect to $d\mu=d^m\theta/(2\pi)^m$, so vacuum has unit density. Gaussian number tails ensure absolute convergence, uniformly for bounded mean excitation number [Supplemental Material (SM), S1 and S9]. As $W$ exhausts Fock space, the projection succeeds with probability tending to one. For positive target densities the common divergence cancels,
\begin{equation}
 \lim_W[\mathfrak R_W(\rho)-\mathfrak R_W(\sigma)]
 =\ln\frac{\Sigma_\sigma(\boldsymbol\theta)}{\Sigma_\rho(\boldsymbol\theta)} .
 \label{difference}
\end{equation}

Order the quadratures as $\boldsymbol R=(\hat q_1,\ldots,\hat q_m,\hat p_1,\ldots,\hat p_m)^T$ with $[\hat q_j,\hat p_k]=i\delta_{jk}$. Write $\boldsymbol d=\langle\boldsymbol R\rangle$ and $V_{jk}=\langle\{\Delta R_j,\Delta R_k\}\rangle/2$. In units of vacuum variance $1/2$, the total mean excitation number is
\begin{equation}
 E=\sum_j\langle\hat a_j^\dagger\hat a_j\rangle
   =(\operatorname{Tr}V+\|\boldsymbol d\|^2-m)/2 .
\end{equation}
Let $M_m(E)$ be the maximum of $\Sigma$ over all $m$-mode Gaussian states at this $E$, and $M_m^0(E)$ the maximum subject to $\boldsymbol d=0$. Compactness ensures existence. Local rotations make both maxima independent of the target. We define
\begin{align}
 \aleph_m(V,\boldsymbol d;\boldsymbol\theta)
 &=\ln\frac{M_m(E)}{\Sigma_{V,\boldsymbol d}(\boldsymbol\theta)},\label{texture}\\
 \aleph_m^0(V;\boldsymbol\theta)
 &=\ln\frac{M_m^0(E)}{\Sigma_V(\boldsymbol\theta)} .
 \label{centered}
\end{align}
Here $\Sigma_V=\Sigma_{V,\boldsymbol 0}$. The superscript $0$ restricts the competing preparations to zero mean. For the same centered input the unrestricted texture exceeds the centered value by $\ln[M_m(E)/M_m^0(E)]$ whenever the density is positive and $E>0$.

Equation~(\ref{difference}) fixes the texture up to a constant at each $E$. Requiring the minimum to vanish fixes that constant uniquely in each class. Both textures are nonnegative. A zero density gives infinite texture. Operationally, $e^{-\aleph_m}$ is the limiting ratio of the input and optimal probabilities that all measured phases fall in the same shrinking window about the target. The same statement holds for $\aleph_m^0$ under the zero-mean constraint.

\begin{figure*}[t]
\centering\includegraphics[width=.86\textwidth]{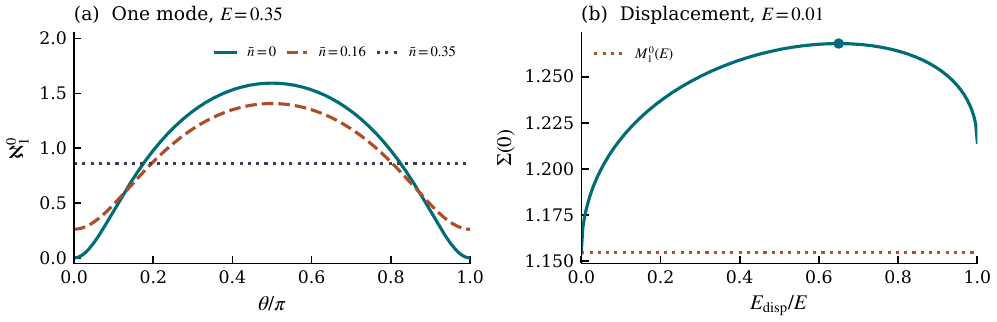}
\caption{How squeezing and displacement affect the reference. (a) Centered states at $E=0.35$. The occupation $\bar n$ before squeezing fixes the mixedness. The thermal state has constant texture $\ln M_1^0(E)$. Only the pure squeezed vacuum reaches zero at alignment. (b) At $E=0.01$, transferring some excitations from squeezing to a real displacement raises the aligned density above $M_1^0(E)$. The right endpoint is a coherent state.}
\label{behavior}
\end{figure*}
%%%%%%%%%%%%%%%%%%%%%%%%%%%%%%%%%%%%%%%%%%%%%%%%%%%%%%%%%%%%%%%%

\textit{Evaluation from Gaussian moments---}To calculate the density, put $Q=V+I/2$ and combine two independent columns of variables into $u=(z^T,w^T)^T$. The coherent-state kernel~\cite{huh} is
\begin{align}
 J&=\frac1{\sqrt2}\begin{pmatrix}I&I\\ iI&-iI\end{pmatrix},\qquad
 H=J^T(I-Q^{-1})J,\nonumber\\
 K_{V,\boldsymbol d}(z,w)&=
 \frac{\exp[\tfrac12 u^THu+u^TJ^TQ^{-1}\boldsymbol d
 -\tfrac12\boldsymbol d^TQ^{-1}\boldsymbol d]}{\sqrt{\det Q}} .
 \label{kernel}
\end{align}
Extracting its Taylor coefficients gives the complete expression
\begin{align}
 \aleph_m&=\ln M_m(E)-\ln\!\Bigg[\sum_{\boldsymbol n,\boldsymbol k}
 \sqrt{\boldsymbol n!\boldsymbol k!}\,e^{-i(\boldsymbol n-\boldsymbol k)\cdot\boldsymbol\theta}
 \nonumber\\[-2pt]
 &\hspace{38mm}\times[z^{\boldsymbol n}w^{\boldsymbol k}]K_{V,\boldsymbol d}(z,w)\Bigg].
 \label{unified}
\end{align}
For $\aleph_m^0$ set $\boldsymbol d=0$ and use $M_m^0$. The kernel determines the input density. The maximum can be calculated once for each $m,E$ and preparation class. S1, S7, and S9 give tail and error bounds.
%%%%%%%%%%%%%%%%%%%%%%%%%%%%%%%%%%%%%%%%%%%%%%%%%%%%%%%%%%%%%%%%

\textit{Representative states---}Vacuum has zero texture in both classes. A thermal product has $\Sigma=1$ for all phases, hence $\aleph_m^0=\ln M_m^0(E)$. Squeezing redistributes this density. For a squeezed vacuum with pair phase $\phi$, the even number amplitudes give
\begin{align}
 \aleph_1^0&=2\ln\frac{F(\tanh r)}
 {|F(e^{i(\phi-2\theta)}\tanh r)|},\nonumber\\
 F(z)&=\sum_{j\ge0}\frac{\sqrt{(2j)!}}{2^j j!}z^j .
\end{align}
The aligned squeezed vacuum maximizes the centered one-mode density at every $E$ [Fig.~\ref{behavior}(a), S2].

For a two-mode squeezed vacuum, the amplitudes of $|n,n\rangle$ are proportional to $(e^{i\phi}\tanh r)^n$. Summing the geometric series gives, for $E=2\sinh^2r$,
\begin{align}
 \aleph_2^0&=\ln M_2^0(E)+\ln\!\big[1+E\nonumber\\
 &\qquad-\sqrt{E(E+2)}\cos(\phi-\theta_1-\theta_2)\big].
\end{align}
Changing the pair phase from alignment to opposition leaves both marginals, all joint number probabilities, and the entanglement unchanged. The density falls by a factor $e^{4r}$ and the texture increases by $4r$.

Coherent states all have $V=I/2$. Their first moments enter explicitly through $\alpha=\langle\hat a\rangle$,
\begin{equation}
 \aleph_1=\ln M_1(E)+E-2\ln\left|\sum_{n\ge0}
 \frac{(\alpha e^{-i\theta})^n}{\sqrt{n!}}\right|,\quad E=|\alpha|^2 .
\end{equation}
The SM catalogue includes squeezed thermal states, independent pairs, and displaced squeezed states. For physical kernels proportional to $\exp[tP(z,w)]$ with $P$ of degree at most two and nonnegative rational coefficients, the full density is elementary in strength and angles when the nonconstant monomials pair distinct variables without overlap. Otherwise even the aligned density is nonelementary on this family (S11).

The reference poses a separate problem. For every fixed $m$, neither calibration admits an elementary formula valid at all energies. On the analytic branch in $\sqrt E$ near vacuum, new factorial radicals survive the optimization (S12). For rational $E$ in a bounded interval and fixed $m$, certified additive error $\epsilon$ requires time polynomial in the input bit length and $\log(1/\epsilon)$. The dimension dependence is essential. For example, S12 gives
\begin{align}
 13.17832719&<M_2^0(1)<13.17832793,\nonumber\\
 6.31485591&<M_1(1)<6.31485649 .
\end{align}

\begin{figure*}[t]
\centering\includegraphics[width=.86\textwidth]{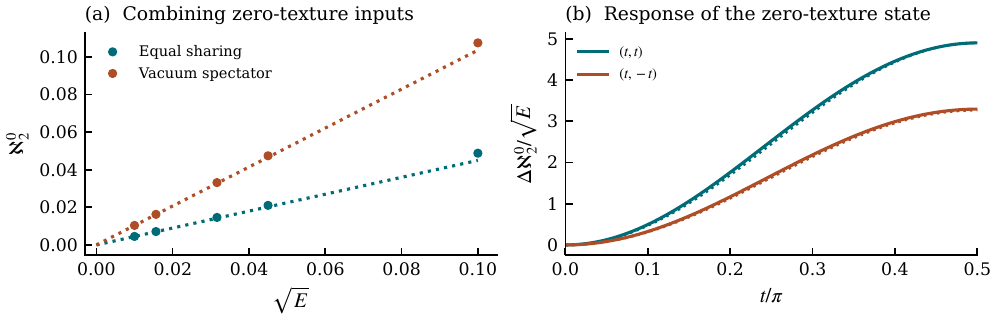}
\caption{Joint preparation and phase sensitivity for centered sources. (a) Two separately optimal inputs have positive joint texture. Equal sharing (teal) costs less than placing all excitations in one mode and appending vacuum (gold). Points use the two-mode bounds of S3. Dotted lines give the leading terms from Eq.~(\ref{weak}). (b) Change from the aligned optimum at $E=10^{-3}$ for common and opposite phase shifts. The dotted curves give the limiting response as $E\to0$.}
\label{pairing}
\end{figure*}
%%%%%%%%%%%%%%%%%%%%%%%%%%%%%%%%%%%%%%%%%%%%%%%%%%%%%%%%%%%%%%%%

\textit{Which Gaussian states have zero texture?---}Figure~\ref{behavior}(b) shows why the choice of reference matters. At $E=0.01$, the peak lies between the squeezed and coherent endpoints, with $1.26799<M_1(0.01)<1.26810$ (S9). This interior optimum persists at all positive excitation numbers.

\noindent\textbf{Theorem 1.} \textit{Structure of the optimal preparations.}
At every $E>0$, every zero-texture Gaussian state in either class is pure. For $m\ge2$ it is entangled across every bipartition of the physical modes. Every unrestricted optimum uses both displacement and squeezing, and
\begin{equation}
 M_m(E)>M_m^0(E).
\end{equation}

The proof in S8 and S9 represents the flat reference as a positive integral over real coherent amplitudes. This bounds the density of an arbitrary Gaussian state by that of a real pure preparation within the same budget. A joint variation of the squeezing and mean shows that a maximum exhausts the budget. The equality conditions then force purity. At a centered optimum a suitable real displacement improves the density to first order while costing only quadratic excitation number. Conversely, an unsqueezed direction admits a first-order gain from pairing. A pairing across any proposed product cut also increases the density, excluding product optimizers. In the centered class the strongest collective squeezing direction is unique and has strictly positive components in the target frame (S13).

Near vacuum the origin of the gain is especially simple. The vacuum interferes with one-excitation amplitudes when displacement is allowed and with local and split two-excitation amplitudes in both classes. A single excitation costs half as much as a pair, so the leading optimal one-excitation amplitudes are twice the individual pair amplitudes. It follows that
\begin{align}
 M_m(E)&=1+\sqrt{m(m+5)E}+O_m(E),\nonumber\\
 M_m^0(E)&=1+\sqrt{m(m+1)E}+O_m(E).
 \label{weak}
\end{align}
The displacement fraction $E_{\rm disp}/E=\|\boldsymbol d\|^2/(2E)$ tends to $4/(m+5)$ in the unrestricted optimum.

For two centered modes, the optimal squeezers act on the sum and difference modes. Their excitation split is certified unique for $0<E\le9/4$. At high $E$ the sum mode receives $86.18\%$ of the excitations and $M_2^0(E)\sim3.52729031\ldots\,E^2$. More generally, $M_m(E)\sim C_m E^m$ and $M_m^0(E)\sim C_m^0 E^m$ with distinct variational coefficients (S8 and S9). For one unrestricted mode, $C_1=4.0117914\ldots$ and the displacement fraction tends to $0.457531\ldots$. At intermediate energies the general problem still requires global optimization.
%%%%%%%%%%%%%%%%%%%%%%%%%%%%%%%%%%%%%%%%%%%%%%%%%%%%%%%%%%%%%%%%

\textit{Composition and phase dependence---}For independent inputs the measured densities multiply. Theorem 1 implies that the best joint preparation outperforms every independent preparation at positive total excitation number.

\noindent\textbf{Theorem 2.} \textit{Composition law.}
Let $\rho$ and $\sigma$ occupy $m$ and $n$ modes with mean excitation numbers $E_1$ and $E_2$. At their respective target phases,
\begin{align}
 \aleph_{m+n}(\rho\otimes\sigma)
 =\aleph_m(\rho)+\aleph_n(\sigma)
 +\ln\frac{M_{m+n}(E_1+E_2)}{M_m(E_1)M_n(E_2)} .
 \label{composition}
\end{align}
For centered calibration replace every $\aleph$ and $M$ by $\aleph^0$ and $M^0$. The logarithmic term is strictly positive for every split with $E_1+E_2>0$.

Even a vacuum spectator adds $\ln[M_{m+n}(E)/M_m(E)]$ to a finite texture. Thus zero-texture states are not closed under tensor products. Figure~\ref{pairing}(a) compares two ways to distribute $E$ among independent centered squeezers. At high excitation the best independent squeezers retain joint texture $0.89898886\ldots+o(1)$. The signed quantity $-\ln\Sigma$ is additive. No additive quantity can simultaneously preserve all equal-energy rugosity differences, vanish on vacuum, and remain globally nonnegative (S1). Loss can increase texture, and discarding a mode can change it in either direction (S1 and S2).

For a fixed preparation, normalization imposes a constraint on the entire angular profile,
\begin{equation}
 \int e^{-\aleph_m(V,\boldsymbol d;\boldsymbol\theta)}d\mu=\frac1{M_m(E)}.
 \label{budget}
\end{equation}
The analogous identity holds for the centered calibration. Distinct continuous density profiles at equal $E$ must cross. A gain over one open range of angles entails a loss elsewhere [Fig.~\ref{behavior}(a)]. For the optimal centered pair, a common rotation changes the phases of all three leading pair amplitudes. Opposite rotations leave the split pair aligned, reducing the response [Fig.~\ref{pairing}(b)].
%%%%%%%%%%%%%%%%%%%%%%%%%%%%%%%%%%%%%%%%%%%%%%%%%%%%%%%%%%%%%%%%

\textit{Information in a phase scan---}A uniform joint phase density characterizes products of thermal states, including vacuum factors. This characterization allows unknown means at the outset and forces them to vanish (S10). Thermal products at positive $E$ have positive texture. At the other extreme, the density can vanish even for a centered pure multimode input. It is strictly positive for every centered single-mode Gaussian and for every Gaussian with all symplectic eigenvalues above $1/2$.

\noindent\textbf{Theorem 3.} \textit{Reconstruction from angular data.}
For centered states, the complete calibrated profile and $m-1$ local mean excitation numbers determine $V$. In the worst case, $m-1$ additional continuous real data are necessary. For mixed Gaussian states with unknown means, one joint phase scan determines $(V,\boldsymbol d)$ locally on an open dense set (S2 and S10).

Indeed, the angular average of $e^{-\aleph_m^0}$ fixes $E$ by strict increase of $M_m^0$. The missing local excitation number then follows by subtraction. For one centered mode, the constant and second Fourier coefficients of $e^{-\aleph_1^0}$ already recover the entire covariance. For each marginal, its local excitation number and second harmonic determine its squeezing. For each pair $i,j$, the harmonics at $\boldsymbol e_i\pm\boldsymbol e_j$ yield four real components of the gradient of a strictly convex function of the cross block. Its injectivity fixes the block. The thermal simplex at fixed $E$ proves necessity since all its members have the same profile. For pure states, logarithmic harmonics recover the pairing matrix directly in a zero-free region. S10 gives the correction due to amplitude zeros.

With unknown means, the first marginal harmonic detects displacement. Five real harmonic components per mode and four per pair give a generically invertible Jacobian. Global ambiguity remains possible. A displaced mode accompanied by thermal spectators cannot reveal how the spectators share a given total excitation number.
%%%%%%%%%%%%%%%%%%%%%%%%%%%%%%%%%%%%%%%%%%%%%%%%%%%%%%%%%%%%%%%%

\textit{Entanglement at finite resolution---}For $m\ge2$ and $E>0$, every optimizer has a positive fidelity gap to biseparable states. Compactness of the optimizing set and continuity of the density therefore give a positive threshold $\delta_m(E)$ below which Gaussian texture certifies genuine multipartite entanglement. S10 gives a certified lower bound procedure for both $\delta_m(E)$ and its centered counterpart $\delta_m^0(E)$.

A detector accepts a cube of full angular width $h$ in each mode. Its probability $P_h$ satisfies
\begin{equation}
 \frac{P_h}{(h/2\pi)^m}=\Sigma+
 \frac{h^2}{24}\sum_j\partial_{\theta_j}^2\Sigma+O_{m,E}(h^4).
\end{equation}
At $E\simeq1.18801\times10^{-5}$ a centered three-mode preparation gives at least $1.0115953$ for this normalized probability at $h=0.5$ rad. The biseparable ceiling for centered Gaussian inputs is $1.0099049$, even allowing arbitrary block states in the decomposition. The measured event thus suffices in principle to certify genuine three-mode entanglement. S4 gives sample counts and a separate two-mode witness robust to loss.

\textit{Conclusions---}At a fixed mean excitation number, Gaussian texture quantifies the logarithmic loss in the probability of reaching prescribed phases relative to the best allowed preparation. The comparison survives the infinite-dimensional limit. Its dependence on the available displacements and on the partition into independently prepared modes explains why even individually optimal sources can lose phase concentration when judged jointly.
%%%%%%%%%%%%%%%%%%%%%%%%%%%%%%%%%%%%%%%%%%%%%%%%%%%%%%%%%%%%%%%%

\textit{Acknowledgments---}
This work is supported by the Natural Science Foundation of Hainan Province under Grant No. 125RC744 and the China Scholarship Council (CSC).
%%%%%%%%%%%%%%%%%%%%%%%%%%%%%%%%%%%%%%%%%%%%%%%%%%%%%%%%%%%%%%%%
\bibliography{references}
\end{document}